\documentclass[12pt,letterpaper]{article}
\usepackage{natbib}
\usepackage{amsmath,amssymb,amsfonts,amsthm,bbm,bm,mathrsfs,stmaryrd}
\usepackage{graphicx,subfigure,float,longtable,siunitx}
\usepackage{multirow,threeparttable,enumitem}
\usepackage{caption,setspace,fancyhdr,appendix}
\usepackage[colorlinks=true, urlcolor=citecolor, linkcolor=citecolor, citecolor=citecolor]{hyperref}
\usepackage{url}

\newtheorem{theorem}{Theorem}
\date{}
\newtheorem{assumption}{Assumption}

\usepackage{algorithm}
\usepackage{algpseudocode}
\floatname{algorithm}{Algorithm}

\usepackage{tcolorbox} 
\usepackage{mdframed}
\usepackage{xcolor}
\definecolor{citecolor}{rgb}{0,0,1}
\usepackage{booktabs}
\def\revision#1{#1}

\begin{document}

\title{\revision{Text-assisted conformal causal inference for randomized trials with missing outcomes}}

\author{\parbox{0.97\textwidth}{\centering Liangbo Lyu$^{1,\dagger}$, Tom Hongyi Liu$^{1, \dagger}$, Fan Li$^{2,3}$, Bingkai Wang$^{1,*}$\\[4pt]
\small \textit{$^1$Department of Biostatistics, School of Public Health, University of Michigan, 1415 Washington Heights, Ann Arbor, MI, USA}\\
\textit{$^{2}$Department of Biostatistics, Yale School of Public Health, New Haven, CT, USA}\\
\textit{$^{3}$Center for Methods in Implementation and Prevention Science, Yale School of Public Health, New Haven, CT, USA}
\\[2pt]
$^{\dagger}$Equal contribution\\
$^{*}$Corresponding email: {bingkai@umich.edu}}}

\markboth%
{L. Lyu and others}
{Conformal causal inference with text covariates in RCTs}

\maketitle


\begin{abstract}
{Unstructured text is increasingly available in randomized trials but is rarely used in standard analyses, largely because it cannot be directly incorporated into conventional regression models. Motivated by the Brighten Study, which collected baseline text on study motivations, we develop a conformal causal inference framework that leverages text covariates to construct prediction intervals for individual treatment effects in randomized trials with missing outcomes. Text information is incorporated through embeddings or large-language-model-based predictions and is used to improve outcome and outcome missingness modeling. We propose two algorithms: one for individuals with observed treatment and outcome information, and one for individuals with baseline covariates only. 
\revision{Under missingness at random, we derive finite-sample marginal coverage bounds that account for estimation of inverse probability weights and, for the second algorithm, calibration using pseudo-outcomes. In addition, we extend our algorithms and their bounds to nonignorable missingness under conditional location shifts between observed and unobserved outcomes.}
\revision{Simulation studies demonstrate that incorporating text can improve coverage when it helps predict outcome missingness and shorten prediction sets when it provides additional prognostic information, particularly in larger trials.  Applications to three randomized trials further illustrate our methods and the distinct roles of outcome and missingness prediction.}
}
\end{abstract}

\section{Introduction}
\subsection{Motivating example: the Brighten Study}

Depression is one of the leading causes of disability worldwide, yet many individuals with depression do not receive adequate or timely care \citep{who2025depression, lewis2019implementing}. To address this gap, the Brighten Study was designed to deliver depression interventions through mobile applications \citep{anguera2016conducting, pratap2018using}. Three apps were evaluated: iPST, which is based on problem-solving therapy \citep{mynors2000randomised}; Project EVO, a therapeutic video game intended to improve cognitive skills associated with depression \citep{anguera2017improving}; and Health Tips, an app that provides basic information on strategies for improving mood. In the Brighten Study, 2,193 participants were randomized to one of the three mobile apps, and comparative effectiveness was assessed using the PHQ-9 score, a standard measure of depressive symptoms \citep{kroenke2001phq}.

A distinctive feature of the Brighten Study is the availability of unstructured baseline text. Specifically, participants reported their reasons for downloading the mobile app through a survey that included nine yes-or-no questions and an open-text response. Example responses include ``brain health; fun; improve relationships; mood; mental health'' in contrast to responses such as ``Amazon gift card'' or ``part of a study''. These responses may capture aspects of participants' motivation and engagement that are not adequately represented by structured covariates such as age and sex. Such information may help explain dropout behavior ($\sim50\%$ missing outcomes in the Brighten Study) and provide additional prognostic information for clinical outcomes.

More broadly, unstructured text is common in clinical research but remains underused in statistical analyses, partly because integrating free text with structured variables requires additional preprocessing and modeling \citep{sedlakova2023challenges}. Even structured covariates, such as education level or comorbidities, are typically represented through dummy variables, without explicitly exploiting their underlying semantic relationships. Motivated by the Brighten Study, we investigate how such information can be incorporated into causal inference for randomized trials with missing outcomes while preserving statistical validity.

\subsection{\revision{Conformal causal inference for individual treatment effects}}

Recent studies have investigated the use of large language models to improve the precision of average treatment effect (ATE) estimation in randomized trials \citep{de2025efficient, ruan2025can}. In this article, we consider a complementary problem motivated by personalized decision-making: predictive inference for individual treatment effects (ITEs).
Unlike ATE estimation, predictive inference for ITEs seeks to quantify uncertainty about the treatment effect for a particular individual.
Conformal causal inference provides a framework for constructing prediction intervals for such individual-level causal effects \citep{lei2021conformal}.

The fundamental idea of conformal prediction is to use observed prediction errors to calibrate the uncertainty of a prediction model. Under exchangeability of the calibration and test data, conformal prediction provides finite-sample marginal coverage guarantees without requiring correct specification of the underlying outcome prediction model. In causal inference, however, the quantity of interest is the contrast between two potential outcomes, at most one of which can be observed for each individual. Existing approaches address this challenge by constructing prediction intervals for counterfactual outcomes \citep{lei2021conformal} or by calibrating observable pseudo-outcomes that serve as proxies for ITEs \citep{alaa2023conformal}. Related methodological developments address covariate shift \citep{yang2022doubly, qiu2022prediction}, non-exchangeability \citep{wang2024conformal}, and unmeasured confounding \citep{jin2023sensitivity}. The objective is to construct prediction intervals that contain the ITE of a new individual with a prespecified probability, such as 90\%, marginally over repeated sampling of the study data and the target individual, rather than conditional on each individual's observed covariates.

\subsection{\revision{Conformal causal inference with missing outcomes and text covariates}}

Outcome missingness introduces an additional challenge for conformal causal inference because prediction errors can only be evaluated among individuals with observed outcomes. Even under missingness at random (MAR), differences in the covariate distributions between respondents and the target population may invalidate standard conformal calibration. Under missingness not at random (MNAR), the conditional outcome distributions may also differ, requiring additional assumptions. Recent work has investigated conformal causal inference with missing outcomes under MAR, with an emphasis on semiparametric efficiency and double-robust asymptotic coverage \citep{gao2025role, song2026conformal}.

To incorporate text covariates, we consider two strategies: transforming text into numerical representations, known as embeddings, and using large language models to generate task-specific predictions directly from structured and unstructured covariates. Both strategies leverage information learned from external data to construct additional features for downstream prediction models. Related approaches have been explored for confounder adjustment in observational studies \citep{veljanovski2024doublelingo, chen2024proximal} and precision improvement for ATE estimation in randomized trials \citep{de2025efficient, ruan2025can}, but have not considered predictive inference for ITEs.

{Our contributions are threefold. First, we develop two weighted conformal procedures for predicting ITEs in randomized trials with missing outcomes and derive finite-sample marginal coverage bounds under MAR. When one potential outcome is observed, we adapt conformal counterfactual prediction to account for incomplete follow-up. When only baseline covariates are available, we extend conformal meta-learning to account for differences between respondents and the trial population. We quantify the effect of estimating the weights on coverage bounds in both settings. For meta-learning, we also account for the discrepancy between pseudo-outcome and ITE prediction errors at a calibration threshold that depends on the test individual.}

{Second, we extend both procedures and their coverage bounds to MNAR by allowing for shifted conditional outcome distributions between respondents and nonrespondents. Varying these shifts allows investigators to assess sensitivity to departures from MAR without refitting the models or repeating calibration.}

{Third, we use simulations and three randomized trials to investigate how text can improve the estimation of calibration weights and when it can narrow prediction sets by improving outcome prediction. As with structured covariates, the value of baseline text for narrowing ITE prediction sets depends on the additional prognostic information it provides. Our simulations suggest that even moderately informative text can substantially shorten prediction sets.}


\section{Notation and assumptions}
Consider a randomized trial with $n$ individuals. For each individual $i$, we define $Y_i$ as the outcome, $A_i$ as the treatment assignment indicator, $S_i$ as the vector of structured baseline covariates, and $U_i$ as the vector of unstructured baseline text covariates. We further define the outcome non-missingness indicator as $R_i$, with $R_i=1$ indicating $Y_i$ is observed and $R_i=0$ otherwise. The observed data are $\{O_i\}_{i=1}^n$ with $O_i = (R_i, R_iY_i, A_i, S_i, U_i)$.

We adopt the potential outcome framework and define $Y_i(a)$ as the potential outcome under treatment $a \in \{0,1\}$. 
Similarly, we define $R_i(a)$ as the potential non-missingness indicator under treatment $a$.
We assume causal consistency such that $Y_i = Y_i(A_i)$ and $R_i = R_i(A_i)$. We denote the full data for individual $i$ by $W_i = (Y_i(1), Y_i(0), R_i(1), R_i(0), A_i, S_i, U_i)$. We make the following assumptions on $W_i$.

\begin{assumption}
    Each $W_i$ is an independent draw from an unknown distribution $\mathcal{P}^W$.
\end{assumption}

\begin{assumption}
    Treatment assignment $A_i$ is independent of \(
\{Y_i(1),Y_i(0),R_i(1),R_i(0),S_i,U_i\}
\) and satisfies $0 < P(A_i=1)<1$.
\end{assumption}

\begin{assumption}
    $Y_i(a)|(S_i,U_i,R_i(a)=1)\overset{d}{=}Y_i(a)|(S_i,U_i,R_i(a)=0) + \delta_a(S_i,U_i)$, where $\delta_a(S_i,U_i)$ is an unknown measurable function and $\overset{d}{=}$ denotes equality in distribution.
Furthermore, there exists a constant $\varepsilon>0$ such that
    $P(R_i(a)=1|S_i,U_i) \ge \varepsilon > 0$.
\end{assumption}

Assumption 1 corresponds to a superpopulation framework, and Assumption 2 specifies randomized treatment assignment, which holds by design. In Assumption 3, the shift in the outcome distribution induced by missingness is represented by a sensitivity function $\delta_a(S_i,U_i)$. The standard MAR assumption is recovered when $\delta_a(S_i,U_i)=0$. In general, $\delta_a(S_i,U_i)$ is unknown and cannot be identified from the observed data. However, by allowing $\delta_a(S_i,U_i)$ to vary over a prespecified range, we can assess sensitivity to departures from MAR (Section~\ref{sec:sensitivity}). \revision{Assumption 3 addresses MNAR through a location shift. Consequently, varying $\delta_a(S,U)$ assesses sensitivity within this family and does not address differences in distributional scale or shape.} Finally, Assumption 3 imposes a positivity condition for outcome observation, which is required for inverse probability weighting. This condition can be more restrictive when text covariates are included, particularly if certain responses strongly predict dropout.

\revision{Unlike the average treatment effect, the distribution of ITEs is generally not identified in randomized trials, even in the absence of missing outcomes. Although randomization identifies the marginal distributions of $Y(1)$ and $Y(0)$, it does not identify their joint distribution. Consequently, uncertainty in predicting ITEs arises not only from finite-sample estimation but also from this fundamental identification limitation. This motivates us to distinguish two prediction settings. In the first setting, one potential outcome is observed, allowing us to construct a prediction interval for the ITE by predicting only the unobserved potential outcome. In the second setting, neither potential outcome is observed, and prediction intervals are generally more conservative.}

The first setting concerns a new individual with observed outcome, treatment, and covariates, denoted by $O_{\textup{test}} = (Y_{\textup{test}}(A_{\textup{test}}),A_{\textup{test}},S_{\textup{test}}, U_{\textup{test}})$. 
Unlike conventional prediction problems that rely only on covariates, this setting uses the additional information on treatment and outcome, thereby removing uncertainty about one component of the ITE. In practice, this setting is relevant when predicting treatment effects for individuals enrolled in the trial, or for observed individuals from the same target population but arising under a different treatment assignment mechanism, such as in an observational study. We formalize this setting in Assumption 4 below.

\begin{assumption}
    $(Y_{\textup{test}}(1),Y_{\textup{test}}(0), S_{\textup{test}}, U_{\textup{test}})$ is independently generated from the same distribution as $(Y(1), Y(0), S, U)$ in  $\mathcal{P}^W$, whereas $P(A_{\textup{test}}|Y_{\textup{test}}(1), Y_{\textup{test}}(0), S_{\textup{test}}, U_{\textup{test}})$ may be arbitrary and unknown. 
\end{assumption}

Under this assumption, our objective is to construct a prediction interval $C(O_{\textup{test}})$ such that
\begin{equation}\label{eq: coverage-setting 1}
     P(Y_{\textup{test}}(1) - Y_{\textup{test}}(0) \in C(O_{\textup{test}})) \ge 1 - \alpha,
\end{equation}
for a prespecified coverage level $1-\alpha$, for example 90\%. 

In the second setting, we observe only the baseline covariates $(S_{\textup{test}}, U_{\textup{test}})$.

\begin{assumption}
    $(Y_{\textup{test}}(1),Y_{\textup{test}}(0), S_{\textup{test}}, U_{\textup{test}})$ is independently generated from the same distribution as $(Y(1), Y(0), S, U)$ in  $\mathcal{P}^W$. 
\end{assumption}

In this setting, our objective is to construct a prediction interval $C(S_{\textup{test}}, U_{\textup{test}})$ such that
\begin{equation}\label{eq: coverage-setting 2}
     P(Y_{\textup{test}}(1) - Y_{\textup{test}}(0) \in C(S_{\textup{test}}, U_{\textup{test}})) \ge 1 - \alpha.
\end{equation}
The interpretation of the prediction interval is the same as in Setting 1, but with less observed information. Consequently, $C(S_{\textup{test}}, U_{\textup{test}})$ will typically be wider than $C(O_{\textup{test}})$ to attain the same coverage probability. Section~4 characterizes the finite-sample corrections to the coverage targets in Equations~\eqref{eq: coverage-setting 1} and~\eqref{eq: coverage-setting 2}.


\section{Proposed Methods}
\subsection{Leveraging language models to incorporate text covariates}

We consider two strategies for incorporating text covariates into conformal causal inference using large language models (LLMs): text embedding and zero-shot prediction.

Text embedding maps text covariates into numerical representations, with semantically similar inputs mapped to nearby points in the embedding space. Let $E_i=g(U_i)\in\mathbb{R}^d$, where $g$ is a pretrained embedding model and $d$ is the embedding dimension. To reduce dimensionality, we apply principal component analysis (PCA) on embeddings to obtain lower-dimensional representations $L_i$, and define the numerical predictors as $\widehat X_i=(S_i,L_i)$. The PCA transformation is fitted using the training fold and applied to the remaining observations, including the test point. In practice, alternative representations, including supervised dimension reduction and regularized regression using the full embeddings, can also be used. 

Zero-shot prediction uses an LLM to directly generate task-specific predictions without fitting the LLM to the trial data. For each individual, we encode $(S_i,U_i)$ into a textual prompt and ask the LLM to predict the potential outcomes and outcome observation status (see Supplementary Figure~S1 for example prompts). Formally, we obtain
\[
\widehat Y_i(1)=m_1(S_i,U_i),\qquad
\widehat Y_i(0)=m_0(S_i,U_i),\qquad
\widehat R_i=m_R(S_i,U_i),
\]
where $m_1$, $m_0$, and $m_R$ denote the prediction rules induced by the LLM. We then use $\widehat X_i=(S_i,\widehat Y_i(1),\widehat Y_i(0))$ for outcome prediction and $\widehat X_i=(S_i,\widehat R_i)$ for missingness prediction. Few-shot prediction, which additionally provides labeled examples in the prompt, can also be used, with the examples selected from the training fold.


\revision{Zero-shot prediction may be particularly useful when relevant clinical knowledge is difficult to learn from a modest trial sample. For example, in a diabetes trial, a pretrained LLM may recognize the implications of systemic glucocorticoid use for glycemic control, whereas a downstream model based on general-purpose embeddings may struggle to learn this relationship from a small number of exposed participants. In practice, prompts should specify the clinical context, treatment interventions, outcome definition, assessment time, and patient characteristics available at the intended prediction time. }

Throughout, we use $\widehat X_i$ as generic notation for the features used in the relevant prediction model, which need not be identical for outcome and missingness prediction.
Importantly, neither LLMs nor flexible machine learning methods are required for our procedures. Without large-language-model augmentation, we simply use $\widehat X_i=S_i$ and leave the remaining steps unchanged. The downstream prediction models may be fitted using conventional regression methods, such as linear or logistic regression, or flexible machine learning methods.

\subsection{\revision{Split conformal prediction with missing outcomes}}

We first introduce the basic ingredients of split conformal prediction underlying both algorithms. Consider predicting an outcome $Y_{\textup{test}}$ given covariates $\widehat X_{\textup{test}}$. Split conformal prediction partitions the data into a training fold $\mathcal T$ for fitting a prediction model $\widehat\mu(\widehat x)$ and a calibration fold $\mathcal C$ for quantifying prediction uncertainty. Specifically, we compute nonconformity scores $s_i=|Y_i-\widehat\mu(\widehat X_i)|$ in the calibration fold and construct the prediction interval
\(
\left\{y:|y-\widehat\mu(\widehat X_{\textup{test}})|
\leq \widehat q_{1-\alpha}\right\},
\)
where $\widehat q_{1-\alpha}$ is the $(1-\alpha)$ quantile of the empirical distribution of the calibration scores augmented with a point mass at $+\infty$ to account for the unknown test score. Under exchangeability of the calibration and test observations conditional on the training data, this procedure achieves finite-sample marginal coverage of at least $1-\alpha$, regardless of whether the prediction model is correctly specified. Intuitively, exchangeability implies that the rank of the test score among the calibration and test scores is uniformly distributed (with random tie-breaking), and the conformal quantile is chosen so that the probability of the test score exceeding this threshold is at most $\alpha$.

With missing outcomes, calibration scores can only be computed among respondents, whose covariate distribution may differ from that of the target population. To account for this distribution shift, we adopt weighted conformal prediction \citep{tibshirani2019conformal, lei2021conformal}. Under randomization and MAR given $(S,U)$, the density ratio between the target population and respondents in treatment arm $a$ is proportional to
\[
w_a(s,u)=\frac{1}{P\{R(a)=1\mid S=s,U=u\}}.
\]
Inverse probability weighting thus assigns greater weight to individuals whose characteristics are underrepresented among respondents.
Let $\mathcal I$ denote the set of calibration observations used for prediction, with scores $s_i$ and estimated weights $\widehat w_i$. Weighted conformal prediction computes $\widehat q_{1-\alpha}$ from the distribution
\begin{equation}
\widehat F=
\frac{\sum_{i\in\mathcal I}\widehat w_i\delta_{s_i}
+\widehat w_{\textup{test}}\delta_{+\infty}}
{\sum_{j\in\mathcal I\cup\{\textup{test}\}}\widehat w_j},
\label{eq:weighted_conformal}
\end{equation}
where $\delta_z$ denotes a point mass at $z$. 

\begin{figure}[p]
    \centering
    \includegraphics[width=0.89\linewidth]{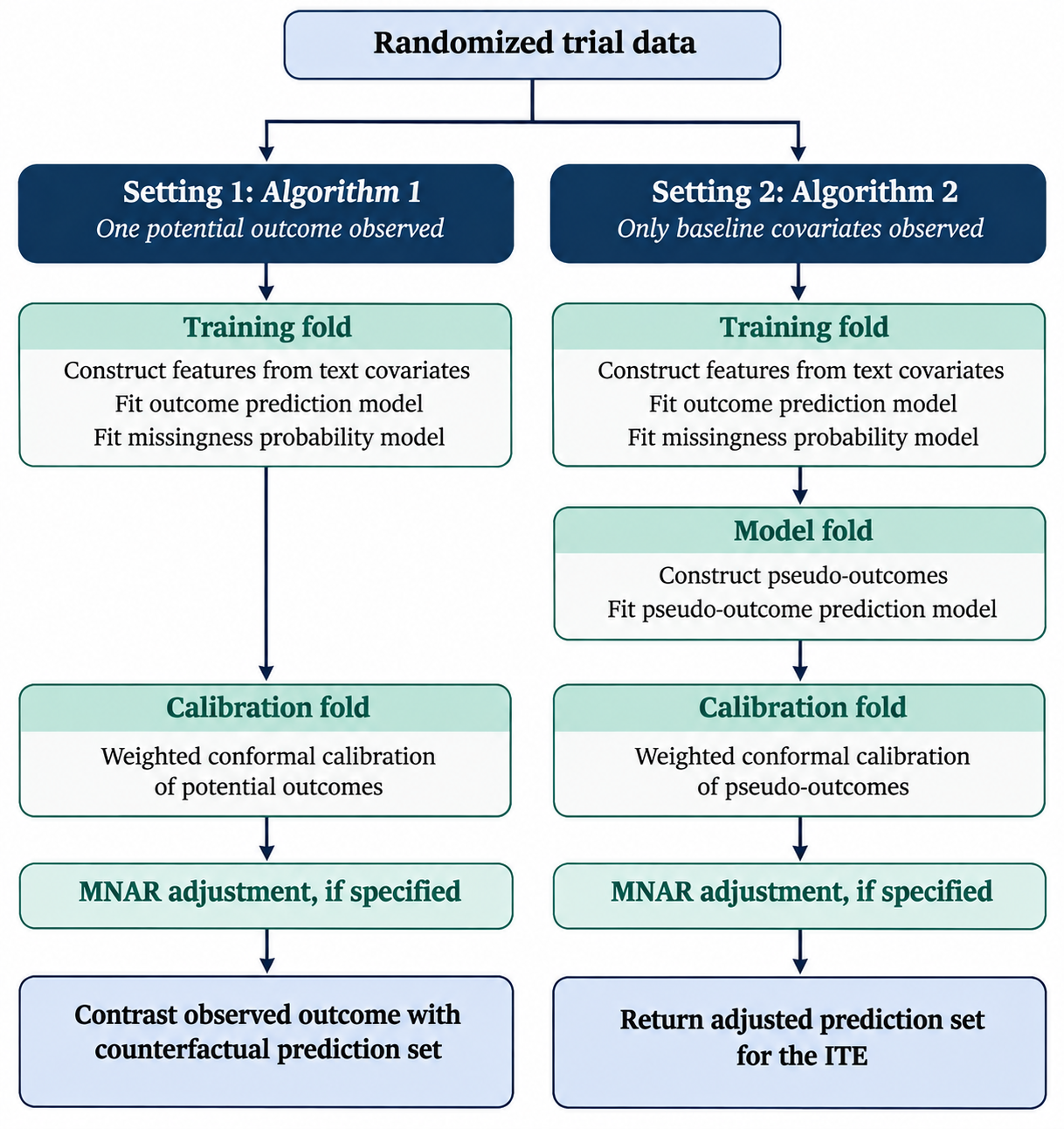}
    \caption{Overview of the proposed procedures for conformal causal inference with missing outcomes.}
    \label{fig:algorithm_overview}
\end{figure}

In the following subsections, we apply weighted conformal prediction to counterfactual outcomes in Setting~1 and pseudo-outcomes in Setting~2, and extend both procedures to accommodate MNAR. Figure~\ref{fig:algorithm_overview} summarizes the two algorithms.


\subsection{\revision{Conformal causal inference for an observed individual (Setting 1)}}

In Setting~1, one potential outcome is observed for the target individual, and thus constructing a prediction interval for the ITE reduces to predicting the unobserved counterfactual outcome. For example, if $A_{\textup{test}}=1$ and $[L_0,U_0]$ is a prediction interval for $Y_{\textup{test}}(0)$, the corresponding ITE interval is $[Y_{\textup{test}}-U_0,Y_{\textup{test}}-L_0]$.

Algorithm~1 summarizes the proposed procedure. Using the training fold, we fit an outcome prediction model $\widehat\mu(a,\widehat x)$ and a model $\widehat p(a,\widehat x)$ for the probability of outcome observation. For each treatment arm $a$, we compute nonconformity scores and inverse probability weights among calibration observations with $A_i=a$ and $R_i=1$. Applying the weighted calibration procedure in Section~3.2 yields a prediction interval for $Y(a)$ in the target population under MAR.

To accommodate MNAR, we instead consider the modified potential outcome
\(
\widetilde Y(a)=Y(a)+\{1-R(a)\}\delta_a(S,U),
\)
which satisfies $\widetilde Y(a)\perp R(a)\mid(S,U)$ under Assumption~3. Since $\widetilde Y_i(a)=Y_i$ among individuals with $A_i=a$ and $R_i=1$, the model fitting and calibration steps remain unchanged. Step~9 transforms the prediction interval for $\widetilde Y(a)$ into a prediction set for $Y(a)$ by accounting for both possible values of $R(a)$. The final ITE prediction set is obtained by contrasting the observed outcome with the counterfactual prediction set.

\begin{algorithm}[!htbp]
\caption{ITE prediction with one observed potential outcome (Setting 1)}
\label{alg:observed}
\small
\noindent\textbf{Input}\quad Trial data, $(Y_{\mathrm{test}},A_{\mathrm{test}},S_{\mathrm{test}},U_{\mathrm{test}})$, coverage $1-\alpha$ and MNAR shifts $\delta_0,\delta_1$ at the test point.
\begin{algorithmic}[1]
\setlength{\baselineskip}{14pt}
\setlength{\itemsep}{1pt}
\State Randomly split the trial data into training ($\mathcal T$) and calibration ($\mathcal C$) folds.
\State Construct $\widehat X$ for all data and the test point, fitting text transformations only on $\mathcal T$ (Section~3.1).
\State Fit the observation model $\widehat p(a,\widehat x)$ on $\mathcal T$. Truncate predictions to $[\epsilon_0,1]$ for prespecified $\epsilon_0>0$.
\State Fit the outcome model $\widehat\mu(a,\widehat x)$ using respondents in $\mathcal T$.
\State For each arm $a$, perform Steps~6--9 with $\mathcal C_a=\{i\in\mathcal C:A_i=a,\ R_i=1\}$.
\State For $i\in\mathcal C_a$, compute $s_i(a)=|Y_i-\widehat\mu(a,\widehat X_i)|$.
\State Obtain $\widehat q_{1-\alpha}(a)$ from \eqref{eq:weighted_conformal} with $\mathcal I=\mathcal C_a$ and $\widehat w_i=1/\widehat p(a,\widehat X_i)$ for $i\in\mathcal C_a\cup\{\mathrm{test}\}$.
\State Construct $\widetilde{C}_a = \{y: |y-\widehat{\mu}(a,\widehat X_{\mathrm{test}})| \le \widehat{q}_{1-\alpha}(a)\}$.
\State Set $C_a(\widehat X_{\mathrm{test}}) =\widetilde C_a \cup(\widetilde C_a-\delta_a)$.
\Statex \textbf{Return} $C(O_{\mathrm{test}})=Y_{\mathrm{test}}-C_0$ if $A_{\mathrm{test}}=1$, and $C(O_{\mathrm{test}})=C_1-Y_{\mathrm{test}}$ if $A_{\mathrm{test}}=0$.
\end{algorithmic}
\end{algorithm}

\subsection{\revision{Conformal causal inference based on covariates (Setting 2)}}

In Setting~2, neither potential outcome is observed. Under MAR, one approach is to  combine separate prediction intervals $[L_a,U_a]$ for $Y_{\textup{test}}(a)$ at level $1-\alpha/2$ into the ITE interval $[L_1-U_0,U_1-L_0]$. This approach, however, can lead to conservative intervals.


Conformal meta-learning \citep{alaa2023conformal} instead uses a single pseudo-outcome as a proxy for the ITE. To illustrate this approach, first consider complete outcomes. Given an outcome model $\widehat\mu(a,\widehat x)$ and the known randomization probability $\pi=P(A=1)$, define
\begin{equation}\label{eq:Z}
Z_i=
\frac{A_i-\pi}{\pi(1-\pi)}
\{Y_i-\widehat\mu(A_i,\widehat X_i)\}
+\widehat\mu(1,\widehat X_i)-\widehat\mu(0,\widehat X_i).
\end{equation}
For an individual independent of the model-fitting data,  conditional on the fitted model, randomization implies
\(
E\{Z_i\mid Y_i(1),Y_i(0),S_i,U_i\}
=Y_i(1)-Y_i(0),
\)
even if the outcome model is misspecified.

For an ITE predictor $\widehat\tau$ fitted independently of the calibration data, Jensen's inequality implies that, conditional on the fitted models, the pseudo-outcome error $|Z_i-\widehat\tau(\widehat X_i)|$ dominates the ITE error $|Y_i(1)-Y_i(0)-\widehat\tau(\widehat X_i)|$ in the monotone convex order. This ordering need not hold at every quantile. The additional variability from randomization can make prediction sets conservative even with a correctly specified outcome model.

To accommodate missing outcomes, Algorithm~2 fits the outcome and missingness models on the training fold and regresses $Z_i$ on $\widehat X_i$ among respondents in the model fold. In the calibration fold, we weight respondents' prediction errors by their estimated inverse observation probabilities. For the test weight, we independently draw $A_{\textup{test}}\sim\operatorname{Bernoulli}(\pi)$ regardless of whether the actual treatment assignment is known. Under MNAR, the same procedure applies to $\widetilde Y(a)$, with an adjustment in Step~9 for the possible missingness patterns.

\begin{algorithm}[!htbp]
\caption{ITE prediction with baseline covariates (Setting 2)}
\label{alg:baseline}
\small
\noindent\textbf{Input}\quad Trial data, $(S_{\mathrm{test}},U_{\mathrm{test}})$, $\pi$, coverage $1-\alpha$ and MNAR shifts $\delta_0,\delta_1$ at the test point.
\begin{algorithmic}[1]
\setlength{\baselineskip}{14pt}
\setlength{\itemsep}{1pt}
\State Randomly split the data into training ($\mathcal T$), model ($\mathcal M$) and calibration ($\mathcal C$) folds of similar size.
\State Construct $\widehat X$ for all data and the test point, fitting text transformations only on $\mathcal T$ (Section~3.1).
\State Fit the observation model $\widehat p(a,\widehat x)$ on $\mathcal T$. Truncate predictions to $[\epsilon_0,1]$ for prespecified $\epsilon_0>0$.
\State Fit the outcome model $\widehat\mu(a,\widehat x)$ using respondents in $\mathcal T$.
\State Using respondents in $\mathcal M$, fit $\widehat\tau$ to predict the pseudo-outcome $Z_i$ in \eqref{eq:Z} from $\widehat X_i$.
\State For $i\in\mathcal C^*=\{i\in\mathcal C:R_i=1\}$, compute $s_i=|Z_i-\widehat\tau(\widehat X_i)|$ using \eqref{eq:Z}.
\State Draw $A_{\mathrm{test}}\sim\mathrm{Bernoulli}(\pi)$ independently for the test weight.
\Statex Obtain $\widehat q_{1-\alpha}$ from \eqref{eq:weighted_conformal} with $\mathcal I=\mathcal C^*$ and $\widehat w_i=1/\widehat p(A_i,\widehat X_i)$ for $i\in\mathcal C^*\cup\{\mathrm{test}\}$.
\State Construct $\widetilde{C} = \{z: |z-\widehat{\tau}(\widehat X_{\mathrm{test}})| \le \widehat{q}_{1-\alpha}\}$.
\State \textbf{Return} $C(\widehat X_{\mathrm{test}})=\widetilde C\cup(\widetilde C-\delta_1)\cup(\widetilde C+\delta_0)\cup(\widetilde C-\delta_1+\delta_0)$.
\end{algorithmic}
\end{algorithm}

\subsection{Sensitivity analysis for outcome missingness not at random}\label{sec:sensitivity}

Outcome missingness not at random is encoded through the distribution shift function \(\delta_a(s,u)\) and is incorporated in Step 9 of Algorithms 1 and 2. In the special case with \(\delta_a(s,u)=0\), the proposed prediction sets reduce to those obtained under MAR. Compared to the traditional MAR assumption conditioning on structured covariates only, our setting additionally involves text covariates and can be more plausible, especially for the Brighten study where reasons to download the app may carry prognostic information for outcome missingness. 

When \(\delta_a(s,u)\neq 0\), the framework naturally yields a sensitivity analysis. By allowing \(\delta_a(s,u)\) to vary over a prespecified range, we can assess how the prediction intervals change under departures from the MAR assumption. In particular, this analysis allows us to identify \emph{tipping points}. For example, if \(C(O_{\textup{test}})\) or \(C(\widehat{X}_{\textup{test}})\) excludes zero under MAR, we can ask what values of the MNAR sensitivity parameters would alter that conclusion. Larger tipping point values indicate that the interval-based conclusion under MAR is more robust to violations of this assumption.
For practical implementation, one can begin with the baseline analysis under \(\delta_a(s,u)=0\), and then consider simple parametric sensitivity models. For example, setting \(\delta_a(s,u)\equiv \delta\) can be used to determine constant tipping points. \revision{Of note, our union-based construction protects against all possible missingness statuses of the unobserved potential outcomes, regardless of their probabilities, which can yield conservative prediction sets when some patterns are unlikely.}

\section{Theoretical Guarantees}

\begin{theorem}
Under Assumptions 1--4, the conformal interval $C(O_{\textup{test}})$ produced by Algorithm 1 satisfies
\begin{equation}\label{coverage: thm1}
    P\big\{Y_{\textup{test}}(1) - Y_{\textup{test}}(0) \in C(O_{\textup{test}})\big\}
    \ge 1 - 2\alpha - h_1 - h_0,
\end{equation}
where, for $a\in\{0,1\}$,
\(
h_a=E\left[
\left|1-\frac{P\{R(a)=1\mid S,U\}}
{\widehat p(a,\widehat X)}\right|
\right].
\)
\end{theorem}

Theorem 4.1 establishes a finite-sample marginal coverage guarantee for the interval $C(O_{\textup{test}})$. 
Here, $h_a$ is the mean absolute relative error of the estimated inverse observation weight in arm $a$.
\revision{This term vanishes if $\widehat p(a,\widehat X)$ consistently estimates $P\{R(a)=1\mid S,U\}$. This requires both an accurate prediction model and a feature transformation that retains the relevant missingness information.}

The $2\alpha$ term allows arbitrary treatment assignment for the test individual (Assumption~4). \revision{Running Algorithm~1 at miscoverage level $\alpha/2$ then yields the bound $1-\alpha-h_0-h_1$.} If $A_{\textup{test}}$ is independent of both potential outcomes and baseline covariates, running at miscoverage level $\alpha$ gives the sharper bound $1-\alpha-\pi_{\textup{test}}h_0-(1-\pi_{\textup{test}})h_1$, where $\pi_{\textup{test}}=P(A_{\textup{test}}=1)$.
\revision{This strengthened result applies, for example, to an independently sampled test individual with randomized treatment assignment, or to an external test individual whose treatment is fixed at $A_{\mathrm{test}}=0$.}



\revision{
\begin{theorem}
\label{thm:algorithm2}
Under Assumptions 1--3 and 5, and assuming that the estimated inverse probability weights are uniformly bounded, the conformal prediction set $C(\widehat X_{\mathrm{test}})$ produced by Algorithm 2 satisfies
\begin{equation}
P\left\{Y_{\mathrm{test}}(1)-Y_{\mathrm{test}}(0)
\in C(\widehat X_{\mathrm{test}})\right\}
\geq 1-\alpha-h-r_n(\alpha),
\label{eq:coverage_algorithm2}
\end{equation}
for any $\alpha\in(0,1)$, where
\(
h=E\left[
\left|1-\frac{P(R=1\mid A,S,U)}
{\widehat p(A,\widehat X)}\right|
\right].
\)
The additional correction term $r_n(\alpha)$ is defined in Supplementary Material A, where we also provide sufficient conditions for $r_n(\alpha)\to0$.
\end{theorem}
}

Theorem 4.2 gives the corresponding coverage guarantee for Algorithm 2. As in Theorem 4.1, the correction term $h$ arises from estimating the missingness mechanism. The additional term $r_n(\alpha)$ accounts for the use of pseudo-outcomes in place of the unobserved ITEs for conformal calibration and the dependence of the weighted calibration quantile on the test point.

\revision{Following \citet{alaa2023conformal}, randomized treatment assignment ensures that the pseudo-outcome conformity score has monotone convex dominance over the corresponding oracle conformity score based on the unobserved ITE. Under additional regularity conditions, this relationship implies that $r_n(\alpha)$ vanishes as the calibration sample size increases for sufficiently small $\alpha$. The range of such $\alpha$ values depends on the fitted prediction functions and is characterized conditional on the training and model folds. Further details are provided in Supplementary Material A.}

Theorems 4.1 and 4.2 highlight two distinct roles of text covariates in conformal causal inference. First, incorporating informative text into the missingness model may improve estimation of the observation probabilities and thereby reduce the coverage correction terms $h_a$ and $h$. Second, incorporating prognostic text into the outcome model may reduce nonconformity scores and yield shorter prediction sets. The extent of these improvements depends on the predictive information retained by the text representation and the accuracy of the fitted prediction models. We investigate these two roles empirically in the following sections.

\section{\revision{Simulation studies}}

\subsection{Simulation design}


We combine two trial sizes ($n=200,500$), two proportions of missing outcomes (30\%, 60\%), and three levels of text informativeness (strong, moderate, and uninformative) to obtain 12 scenarios.

For each individual $i$, we independently generate a structured covariate $S_i\sim N(0,1)$ and a latent covariate $H_i\sim N(0,1)$ representing baseline engagement. Treatment is assigned as $A_i\sim\operatorname{Bernoulli}(0.5)$. To generate text covariates, we construct three phrase banks containing 50 phrases each, representing intrinsic, neutral, and extrinsic motivations. Examples include ``mental health,'' ``seemed interesting,'' and ``gift card,'' respectively. Depending on the value of $H_i$, each text covariate $U_i$ consists of five phrases independently sampled from a candidate phrase bank comprising one or two of these banks. Independently, $U_i$ is set to ``No response'' with probability 0.02. See Supplementary Material~B.1 for details.

We generate modified potential outcomes from
\[
\widetilde Y_i(a)
=
\beta_S S_i+\beta_H H_i
+a(1+0.5S_i+H_i)
+(0.7+0.4|H_i|)\epsilon_{ia},
\]
where $(\epsilon_{i0},\epsilon_{i1})$ follows a bivariate standard normal distribution with correlation $\rho=0.5$, independently of the baseline covariates. The probability of outcome observation under treatment $a$ is
\(
p_a(S_i,U_i)
=
\max[0.1,\operatorname{expit}
\{\eta_a+\gamma_S S_i-\gamma_U T(U_i)\}],
\)
where $T(U_i)$ is the standardized conditional mean of $H_i$ given $U_i$, and $\eta_a$ is calibrated to achieve the desired marginal proportion of missing outcomes. 
Let $\xi_i\sim\operatorname{Uniform}(0,1)$ be independent of the other generating variables. 
We define $R_i(a)=I\{\xi_i<p_a(S_i,U_i)\}$ and
\(
Y_i(a)=\widetilde Y_i(a)-\{1-R_i(a)\}\delta_a.
\)
By construction, $\widetilde Y_i(a)$ is independent of $R_i(a)$ given $(S_i,U_i)$, and the potential outcomes satisfy Assumption~3. We set $\delta_0=\delta_1=0$ in the primary simulations and consider nonzero shifts in the Supplementary Material.

Under strongly informative text, we set $(\beta_S,\beta_H)=(1,5.5)$ and $(\gamma_S,\gamma_U)=(0.2,2.1)$, such that the latent covariate contributes substantially more predictive information than the structured covariate. Under moderately informative text, we set $(\beta_S,\beta_H)=(3.95,3.95)$ and $(\gamma_S,\gamma_U)=(1.49,1.49)$, giving the structured and latent covariates more comparable contributions. Under uninformative text, we retain the latter outcome model but generate text from an independent latent variable and set $(\gamma_S,\gamma_U)=(2.11,0)$. These choices yield similar overall outcome variability across scenarios while varying the information provided by text covariates.

For each simulated trial, we implement Algorithms~1 and~2 under three model specifications. The structured-only specification uses $S_i$ alone, whereas the embedding specification additionally includes the first five principal components of the text embeddings obtained from all-MiniLM-L6-v2. Both specifications use arm-specific linear regression for outcome prediction and logistic regression with $\ell_2$ regularization for missingness prediction. All data-adaptive preprocessing, including principal component analysis, is performed within the training fold. The oracle specification uses the true observation probabilities and the true conditional means $E\{\widetilde Y_i(a)\mid S_i,U_i\}$. 
For Algorithm~2, the second-stage regression of the pseudo-outcome is linear in the predictors.

We allocate 40\% and 60\% of the trial sample to training and calibration, respectively, for Algorithm~1, and use three approximately equal-sized folds for Algorithm~2. Estimated observation probabilities are truncated below at 0.10. For each scenario, we generate 500 independent trials, each with 1,000 independently sampled test individuals from the entire trial population. Treatment assignment for the test individuals is randomized.
We evaluate empirical marginal coverage at $\alpha=0.1$ and the median length of the prediction sets normalized by the population standard deviation of $Y(A)$.


\subsection{Simulation results}
\begin{figure}[p]
    \centering
    \includegraphics[width=\textwidth]{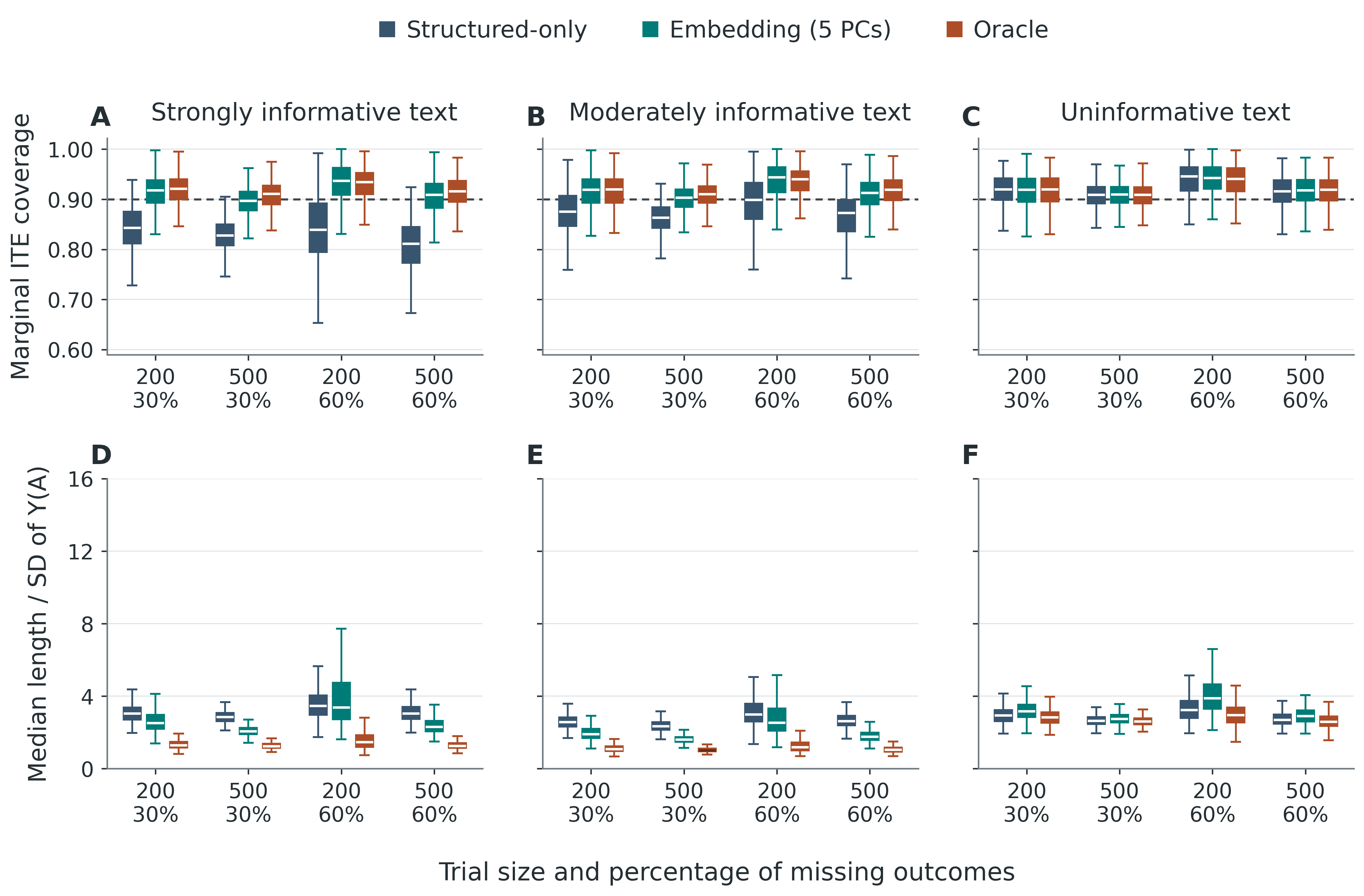}
    \caption{Simulation results for Algorithm~1 with $\alpha=0.1$. The upper panels show empirical marginal coverage, with the dashed line indicating 90\% coverage. The lower panels show the median prediction-set length normalized by the population standard deviation of $Y(A)$. Columns distinguish the three levels of text informativeness. Each boxplot summarizes 500 simulated trials, with 1,000 independent test individuals per trial. Infinite prediction sets are retained when computing the length summaries.}
    \label{fig:simulation_alg1}
\end{figure}

When text is strongly informative, coverage for Algorithm~1 generally falls below 90\% with structured covariates alone. Adding embeddings improves coverage and shortens prediction sets, particularly in larger samples (Figure~\ref{fig:simulation_alg1}). With moderately informative text, $n=500$, and 60\% missingness, embeddings yield 91.0\% coverage and reduce the normalized median length by 33\%, from 2.62 to 1.76.
With uninformative text at the same sample size and missingness rate, embeddings increase the normalized median length from 2.70 to 2.89. When few calibration outcomes are observed, all three specifications can yield uninformative sets.

To distinguish the roles of outcome and missingness prediction, we conduct additional simulations that vary their model specifications independently (Supplementary Material B.2). The results show that better outcome prediction generally shortens prediction sets and can improve coverage. Better missingness prediction can improve coverage by giving more weight to individuals underrepresented among respondents.

\begin{figure}[p]
    \centering
    \includegraphics[width=\textwidth]{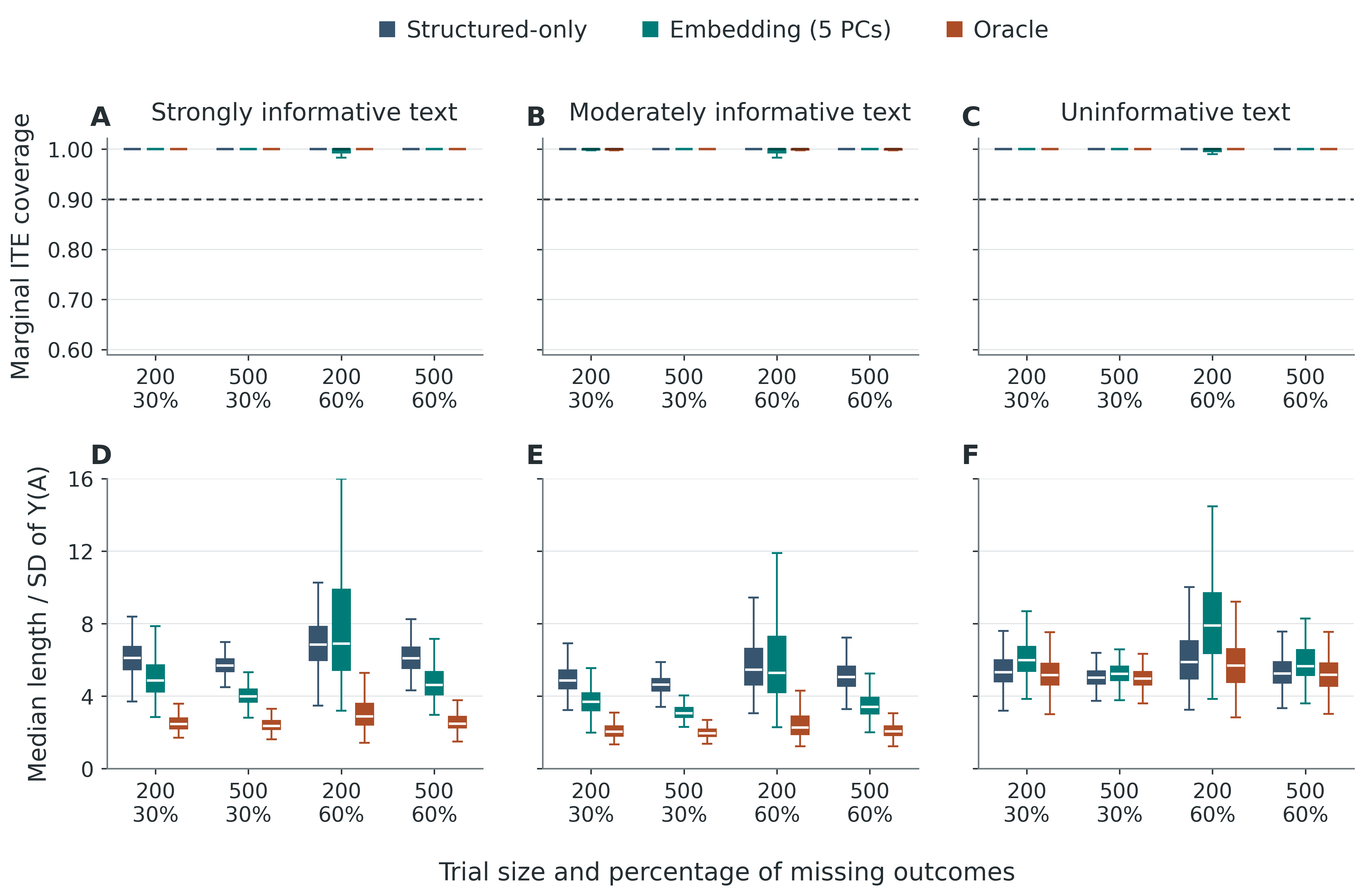}
    \caption{Simulation results for Algorithm~2 with $\alpha=0.1$. Panels, model specifications, and performance metrics are defined as in Figure~\ref{fig:simulation_alg1}. Each method uses the corresponding predictors in the second-stage pseudo-outcome regression.}
    \label{fig:simulation_alg2}
\end{figure}

Algorithm~2 attains 98.9--100.0\% coverage across all scenarios (Figure~\ref{fig:simulation_alg2}), consistent with the additional variability of the pseudo-outcomes. Informative text generally shortens prediction sets, particularly in larger samples, whereas uninformative text can increase their length.

Additional simulations  in Supplementary Material B.2--B.5 investigate differential missingness, shift misspecification, alternative embeddings, and limited calibration data.

\subsection{Semi-synthetic simulations based on the Brighten Study}

To further evaluate the proposed methods using real text covariates, 
we independently resample trial and test profiles from Brighten participants. Potential outcomes and observation indicators depend on baseline PHQ-9 scores and a motivation score derived from participants' text using a prespecified dictionary. We compare the same three specifications at $n=500$ with 30\% or 60\% missingness under MAR (Supplementary Material B.1).

Table~\ref{tab:simulation_brighten} summarizes the results. For Algorithm~1, structured-only adjustment yields undercoverage at both missingness proportions, whereas incorporating text embeddings achieves coverage above the nominal level and reduces normalized median prediction-set lengths by 45.7\% and 28.7\% under 30\% and 60\% missingness, respectively. For Algorithm~2, incorporating text reduces prediction-set lengths by 47.9\% and 20.6\%, respectively, although coverage remains conservative.

\section{Data applications}

We apply the proposed methods to three randomized trials.
For illustration, we use leave-one-out prediction with $\alpha=0.1$ and random forests. All data-adaptive preprocessing and model selection take place within the training fold (Supplementary Material C.1).
\revision{For each participant with an observed outcome, we also predict $Y_i(A_i)$ without using its observed value. Coverage of these held-out factual outcomes, reported by treatment arm, provides a diagnostic for outcome prediction. As a cautionary note, it does not directly assess coverage of the ITE, which is unobservable.}



\subsection{Re-analysis of the Brighten Study}

Of 1,381 Brighten participants with recorded treatment assignments, 643 (46.6\%) have observed Week~1 PHQ-9 severity scores, ranging from 1 (minimal) to 5 (severe). We compare a policy assigning iPST or Project EVO according to their relative allocation probabilities with Health Tips, using $\pi=2/3$ as a working probability (Supplementary Material~C.1). 


We augment demographics and baseline PHQ-9 scores with participants' reasons for downloading the app. Adding all-MiniLM-L6-v2 embeddings reduces held-out mean squared error from 0.252 to 0.101 for missingness and from 0.917 to 0.876 for severity (Supplementary Figure~S2). Zero-shot predictions from GPT~5.2 and Gemini~3.1-flash also improve missingness prediction but add little to outcome prediction. {For conformal inference, we decide whether to include text separately for each model by threefold cross-validation within the training fold.}

Under MAR, factual coverage ranges from 88.1\% to 89.6\% for controls and from 91.4\% to 93.0\% for treated participants (Table~\ref{tab:data_applications}). \revision{Since factual coverage are only evaluated among respondents, these results need not generalize to the full trial population and Theorem~4.1 does not guarantee ITE coverage in this
selected population.}
Regarding interval lengths, we intersect the ITE sets with their feasible ranges (4 for Algorithm~1 and 8 for Algorithm~2). Unlike in Section~5.3, where motivation was prognostic by design, text adds little prognostic information here. Mean lengths for Algorithm~1 vary only from 3.08 to 3.12 (77--78\% of the feasible range).
For Algorithm~2, evaluated in all 1,381 participants, mean lengths range from 7.06 to 7.40 (88--93\% of the feasible range), leaving little information about individual effects.

\revision{We next examine whether conclusions about the direction of individual effects persist under departures from MAR. For the embedding specification, we vary a common shift $\delta_0=\delta_1=\delta$ in both directions, allowing nonrespondents to have more severe ($\delta<0$) or less severe ($\delta>0$) symptoms than comparable respondents in the same arm. Fractional shifts refer to the numerical scores assigned to the severity categories.}
\revision{Under MAR, the Algorithm~1 prediction sets lie entirely on one side of zero for 55 of 643 respondents (8.6\%). Of these, 15 remain on that side whether nonrespondents are assumed to score half a unit higher or lower. At a shift of one unit, none of the 55 sets remains on the same side of zero under both signs. For Algorithm~2, all prediction sets contain zero under every shift considered (Supplementary Material C.2).}

\subsection{Analyses of two additional randomized trials}

To further evaluate the proposed methods in different clinical settings, we consider two additional randomized trials using complete primary outcomes. Results are presented in Table~\ref{tab:data_applications}.

The first trial randomized 224 participants receiving antiretroviral therapy to mobile phone reminders and peer counseling or standard care \citep{abdulrahman2017mobile}. The outcome was the six-month change in medication adherence percentage. With only structured covariates available, this trial illustrates the contribution of pretrained language models without free text.
Relative to structured-only adjustment, GPT zero-shot predictions reduce mean lengths by 41.2\% and 45.5\% for Algorithms~1 and~2, respectively, and Gemini by 31.2\% and 35.1\%. Factual coverage ranges from 89.8\% to 90.7\%, suggesting that shorter prediction intervals are not accompanied by substantial deterioration in factual-outcome coverage.

The second trial randomized 226 adults with type~1 diabetes in a 2:1 ratio to continuous glucose monitoring with or without routine confirmatory blood glucose monitoring \citep{aleppo2017replace}. The outcome was the percentage of time in the target range (70--180 mg/dL) at 26 weeks. Baseline text described medical conditions and medications. In this application, GPT zero-shot predictions reduce mean prediction-set lengths by 10.7\% and 15.0\% for Algorithms~1 and~2, respectively, whereas Gemini yields smaller reductions of 3.6\% and 2.4\%. In contrast, incorporating text embeddings increases the corresponding lengths by 7.7\% and 4.2\%. These results show that the improvement from text covariates depends on the choice of text representation. Factual-outcome coverage ranges from 87.2\% to 92.2\% across specifications and treatment arms.

\section{Discussion}
Motivated by the increasing availability of unstructured text in clinical research, we develop a conformal causal inference framework for incorporating text covariates into the prediction of individual treatment effects in randomized trials with missing outcomes. The proposed algorithms accommodate text-derived features in both outcome and missingness models and provide finite-sample marginal coverage guarantees under stated assumptions. 
\revision{As with structured covariates, text is most useful for narrowing ITE prediction sets when it adds moderate to strong prognostic information and the trial includes enough observed outcomes to learn this relationship. Investigators can assess the value of text by comparing prediction errors with and without it using cross-validation within the training fold. We recommend making this comparison separately for the outcome and missingness models.}
More broadly, this work motivates future research on integrating other data modalities, such as imaging and genetic data, into conformal causal inference.

When outcomes may be missing not at random, the proposed sensitivity analysis asks how much the outcome distribution among nonrespondents would have to shift relative to comparable respondents for an ITE prediction set to include zero. The answer depends on the assumed form of the departure from MAR. Complementary approaches assess sensitivity to unmeasured confounding \citep{jin2023sensitivity} or use an instrumental variable to model nonignorable missingness \citep{yi2025conformal}.

\revision{The empirical benefits of large-language-model-derived features may change as language models and text representations evolve. Importantly, the proposed statistical framework is model-agnostic and can accommodate alternative feature-construction and prediction methods without changing the underlying conformal calibration procedures.}





\section*{Data and code availability}
\begin{sloppypar}
The code is available at \url{https://github.com/BingkaiWang/conformal-trials-text}. Links and instructions for accessing the original trial data are provided in the same repository.
\end{sloppypar}

\section*{Acknowledgments}
We used GPT 6.2 Astra to polish the language of our manuscript, response letter, and supplementary materials. We have carefully reviewed all AI-generated materials.


\bibliographystyle{apalike}
\bibliography{library}

\clearpage
\markboth{L. Lyu and others}{Conformal causal inference with text covariates in RCTs}

\clearpage

\clearpage

\clearpage

\begin{table}[p]
\centering
\caption{Semi-synthetic simulation results based on baseline covariates from the Brighten Study. Coverage is reported as a percentage, with Monte Carlo standard errors in parentheses. Length denotes the median prediction-set length normalized by the population standard deviation of $Y(A)$.}
\label{tab:simulation_brighten}
\begin{tabular}{llrrrr}
\hline
& & \multicolumn{2}{c}{Algorithm 1} & \multicolumn{2}{c}{Algorithm 2}\\
\cline{3-4}\cline{5-6}
Missing & Specification & Coverage & Length & Coverage & Length\\
\hline
30\% & Structured-only & 85.9 (0.16) & 2.43 & 100.0 (0.00) & 4.95\\
& Embedding & 91.3 (0.12) & 1.32 & 99.3 (0.06) & 2.58\\
& Oracle & 90.8 (0.10) & 0.54 & 99.4 (0.03) & 1.12\\[2pt]
60\% & Structured-only & 85.7 (0.26) & 2.86 & 99.8 (0.02) & 5.82\\
& Embedding & 92.6 (0.15) & 2.04 & 98.1 (0.12) & 4.62\\
& Oracle & 91.8 (0.14) & 0.56 & 99.0 (0.05) & 1.22\\
\hline
\end{tabular}
\end{table}

\clearpage

\begin{table}[p]
\centering
\small
\caption{Empirical coverage of held-out factual potential outcomes and mean ITE prediction-set lengths with $\alpha=0.1$. Factual coverage is evaluated separately by treatment arm using the arm-specific prediction procedure underlying Algorithm~1. For the Brighten Study, factual coverage and Algorithm~1 lengths are evaluated among respondents, whereas Algorithm~2 lengths are evaluated among all eligible participants. Lengths are reported in severity-category units for Brighten and percentage points for the other two trials. For the Brighten Study, ITE prediction sets are restricted to their feasible ranges before calculating lengths. Percentage changes in length use unrounded means.}
\label{tab:data_applications}\label{LastPage}
\begin{tabular}{llrrrr}
\toprule
& & \multicolumn{2}{c}{Factual coverage (\%)}
& \multicolumn{2}{c}{Mean ITE length}\\
\cmidrule(lr){3-4}\cmidrule(lr){5-6}
Trial & Specification
& $A=0$ & $A=1$
& Alg.~1 & Alg.~2\\
\midrule
Brighten
& Structured-only & 88.1 & 91.4 & 3.08 & 7.11\\
& Embedding & 89.6 & 92.0 & 3.11 & 7.40\\
& Zero-shot (GPT) & 88.8 & 92.8 & 3.12 & 7.22\\
& Zero-shot (Gemini) & 88.5 & 93.0 & 3.08 & 7.06\\[3pt]
Mobile phone reminders
& Structured-only & 90.5 & 90.7 & 40.78 & 93.07\\
& Zero-shot (GPT) & 90.5 & 89.8 & 23.99 & 50.69\\
& Zero-shot (Gemini) & 90.5 & 89.8 & 28.08 & 60.41\\[3pt]
Glucose monitoring
& Structured-only & 89.6 & 87.2 & 26.73 & 63.66\\
& Embedding & 90.9 & 89.9 & 28.80 & 66.33\\
& Zero-shot (GPT) & 92.2 & 88.6 & 23.87 & 54.09\\
& Zero-shot (Gemini) & 90.9 & 89.9 & 25.76 & 62.11\\
\bottomrule
\end{tabular}
\end{table}

\end{document}